\documentclass[final,english]{bullsrsl}

\usepackage[latin1]{inputenc}
\usepackage[T1]{fontenc}

\usepackage{natbib}          

\usepackage{graphicx}

\begin{document}
\title{Does Magnetism Play by the Same Rules in Classical Be Stars?}





\author[affil={1}, corresponding]{Patrick}{Stanley}
\author[affil={1}]{Tali}{Natan}
\author[affil={1}]{V\'eronique}{Petit}
\author[affil={2}]{Coralie}{Neiner}
\author[affil={3,4}]{Gregg}{Wade}
\author[affil={5}]{Colin P.}{Folsom}
\author[affil={2,6}]{Jonathan}{Labadie-Bartz}
\author[affil={1}]{James}{MacDonald}
\author[affil={7}]{Mary}{Oksala}


\affiliation[1]{University of Delaware, Newark, United States}
\affiliation[2]{LIRA, Observatoire de Paris, Universit\'e PSL, CNRS, Sorbonne Universit\'e, Universit\'e Paris Cit\'e, CY Cergy Paris Universit\'e, 92190}
\affiliation[3]{Queen's University, Kingston, Canada}
\affiliation[4]{Royal Military College of Canada, Kingston, Canada}
\affiliation[5]{Tartu Observatory, University of Tartu, Tartu, Estonia}
\affiliation[6]{DTU Space, Technical University of Denmark, Lundtofte, Denmark}
\affiliation[7]{California Lutheran University, Thousand Oaks, United States}


\correspondance{pstanley@udel.edu}


\maketitle

\begin{abstract}
The Magnetism in Massive Stars (MiMeS) survey established that roughly 10\% of O- and B-type stars are magnetic and that they have strong, stable, dipole magnetic fields. But Classical Be stars seemingly do not follow this set of rules as none have unambiguously detected magnetic fields. This lack of strong dipolar fields lines up with theoretical studies showing that magnetic fields will destroy Keplerian disks and cause stellar rotation to spin down on observable timescales. On the other hand, a proposed formation scenario for Be stars is through binary interaction, and binary interaction is a theorized mechanism for the generation of magnetic fields in massive stars. So while it is possible that Be stars truly do not follow the same rules, perhaps detecting magnetic fields on Be stars is simply much harder due to their physical properties. To answer whether the MiMeS sample of Be stars \textit{may} be magnetic, we calculated detection upper limits for the magnetic field by performing a Bayesian statistical analysis on the MiMeS Classical Be star sample. We attempted to account for the added difficulty of detecting magnetic fields in Be stars by using a method that pairs a synthetic stellar spectrum with observed polarization data to simulate the absence of emission lines. From comparing our detection upper limits to that of the normal B-type star MiMeS sample and to the distribution of magnetic field strengths of known magnetic stars, we are able to determine how likely it is that the Be stars in the MiMeS survey play by the same magnetic rules.  
\end{abstract}

\section{Introduction}

The Magnetism in Massive Stars (MiMeS) large-scale spectropolarimetric survey \citep{2016MNRAS.456....2W} established that roughly 10\% of massive O- and B-type stars have detectable magnetic fields. 
These magnetic fields are typically strong (100 to 10000 G), globally organized with a dipolar structure, and stable over long timescales \citep{Bagnulo2006,2016MNRAS.456....2W,2017MNRAS.465.2432G}.
These "rules" of magnetism are likely caused by the origin of the field itself; however, the mechanism(s) behind this are not clear.
One proposed origin is that the magnetic field forms during star formation and is "frozen in" once the radiative envelope develops \citep{1982ARA&A..20..191B}.
Fields that originate in this way are expected to have strong, large-scale magnetic fields, as is observed for massive stars.
Another proposed mechanism for the formation of the magnetic field is through binary interaction such as a merger or mass transfer \citep{2009MNRAS.400L..71F,Schneider2019}. 
A magnetic field formed in this manner is expected to be initially more complex, but will settle into a dipolar structure over time \citep{2026A&A...713A...6O}.

Classical Be stars are defined as non-supergiant B stars that currently have, or at one point in time had, Balmer emission lines originating from an outflowing Keplerian disk of material around the star \citep{1987pbes.coll....3C, 2003PASP..115.1153P}.
Rapid rotation is a necessary, but not sufficient, condition for forming Be star disks. Be stars rotate on average at 88\% of their critical rotational velocity \citep{2005A&A...440..305F}.
Recent studies also find that a growing number of Classical Be stars have stripped or evolved companions \citep{2011Ap&SS.332....1R,2018ApJ...853..156W,2026A&A...707A.334N}, while also lacking main-sequence companions \citep{2020A&A...641A..42B}.
Together, this indicates that binary interaction has occurred in their past. 
Since binary interaction is thought to be able to generate a magnetic field, it is plausible to suppose that Be stars may host magnetic fields.
However, a preliminary analysis of the Classical Be stars in the MiMeS survey found that none have detectable magnetic fields \citep{2016ASPC..506..207W}.

On one hand, a lack of magnetic Be stars is not entirely surprising.
Magnetic stars are known to spin-down very rapidly \citep{2009MNRAS.392.1022U}, which quickly slows the rotation of rapidly rotating stars.
Since this spin-down also depends on the mass-loss rate, magnetic O-type stars will spin-down much faster than B-type stars.
However, this does not mean that all magnetic stars are slowly rotating, since rapidly rotating magnetic stars do exist \citep{2010MNRAS.405L..51O,2013MNRAS.428.1686G,Rivinius2013}.
These magnetic rapid rotators can also show emission due to a co-rotating magnetosphere, however there are observational differences allowing the separation of a Keplerian disk and magnetosphere.
The existence of rapidly rotating magnetic stars means that such a star would likely have obtained its magnetic field or its rapid rotation very recently.
Furthermore, \cite{2018MNRAS.478.3049U} performed a theoretical study of the impact of a dipolar magnetic field on an existing Keplerian disk.
They found that a dipolar magnetic field as weak as 10 G is able to quickly disrupt an existing Keplerian disk, while a field of 100 G can completely destroy the disk.
Thus, any rapidly rotating massive star with a magnetic field following the same "rules" as other massive stars would be unable to form a disk and would not be observed as a Be star.
Therefore, it is difficult to reconcile the rapid rotation and Keplerian disks of Be stars with the presence of a large-scale, organized magnetic field at their surfaces.

On the other hand, detecting magnetic fields is more difficult for Classical Be stars compared to the typical B-type star, so it is possible that the observed 0\% incidence is a consequence of observation biases.
The difficulties in detecting and characterizing magnetic fields is discussed in the following section.

\section{Detection and Characterization of Magnetic Fields}

The detection of magnetic fields is done by looking for circular polarization signals across spectral lines. 
Spectropolarimetric data consists of three components: (1) a typical stellar spectrum (Stokes I), (2) the circular polarization spectrum (Stokes V), and (3) the null spectrum.
The null spectrum is calculated such that any astrophysical polarization cancels out and subsequently provides us with information about instrumental noise.
When the magnetic field is weak, less than \textasciitilde 1 kG, the Stokes V signals are very small. This is particularly true for rapidly rotating stars, where the Stokes V signal is spread over the large width of spectral lines.
However, the shape of the Stokes V signal (and its corresponding spectral line in Stokes I) are similar for each spectral line with amplitudes that scale linearly with the rest wavelength, the depth, and magnetic sensitivity of the spectral line \citep{1997MNRAS.291..658D}.
To increase the signal-to-noise ratio (SNR) of our magnetic detections (and reduce the upper limits of non-detections), the MiMeS survey uses the least-squares deconvolution (LSD, \citealt{1997MNRAS.291..658D}) method.
This method calculates profiles akin to weighted averages of the Stokes I, V, and null profile.
This LSD profile contains information about the common shape of the selected spectral lines at a much higher SNR than any individual line.
Using both the Stokes V and Stokes I LSD profiles, we calculate the longitudinal magnetic field (B$_\ell$), which is the field along our line-of-sight integrated over the visible stellar disk.

In the case of Classical Be stars, using this method to detect magnetic fields is significantly less effective, primarily because of the contamination of the spectrum by the circumstellar emission from the disk.
Let us consider two cases:
\begin{enumerate}
    \item A star where the magnetic field is in the stellar photosphere and it extends outward in the wind and disk of the Be star; in the case of a dipolar magnetic field, the field strength decreases very rapidly as the cube of distance. Therefore, circular polarization mainly comes from the underlying photospheric absorption line rather than from any emission.
    \item A star where a magnetic field is also generated in the disk; in this case the resulting circular polarization of lines containing emission might be more complex and have different shapes than photospheric lines. However, considering that no magnetic fields have been detected in our sample, any circular polarization from the disk (regardless of whether the disk's magnetic field is dipolar or more complex) must be small. Since there is no evidence of a magnetic disk, our analysis assumes that the disk does not contribute to the circular polarization. 

\end{enumerate}
This means that the presence of emission in the Stokes I spectrum will not prevent the detection of magnetic fields with the LSD method (including emission lines) because the presence of a Stokes V signal is enough to indicate the presence of a magnetic field.
However, an accurate calculation of the stellar longitudinal magnetic field becomes impossible, as both Stokes V and the underlying photospheric Stokes I are needed to calculate B$_\ell$. In this case the Stokes V LSD profile will not be affected by emission, but the Stokes I LSD profile will be.

To solve this problem, we follow \cite{2013MNRAS.429.1027A} in adopting a 'hybrid' approach to the analysis of our sample of 71 Classical Be stars.
This approach combines the observed (and presumed uncontaminated) Stokes V spectrum with a synthetic Stokes I spectrum representing the Be star's photospheric spectrum in the absence of any emission.

\section{Method}
For each star, we use line lists and model atmospheres from the VALD database \citep{2015PhyS...90e4005R} based on the effective temperature and surface gravity estimated from literature or the BeSS database \citep{2011AJ....142..149N}.
We combine this with a synthetic spectrum generated using the local thermal equilibrium (LTE) spectrum synthesis code Synth3 \citep{PhysicsofMagneticStarsADSBibcode:2007pms..conf..109K}.
We apply rotational broadening to the synthetic spectrum using the projected rotational velocity and radial velocity estimated from select spectral lines as well as a 2 km/s macroturbulence.
We match the resolution, wavelength grid, and noise level of our synthetic spectrum observation to the actual observation.

We use the Python package specpolFlow \citep{2025JOSS...10.7891F} to create our LSD profiles and calculate the longitudinal magnetic field.
We are also able to calculate a false alarm probability (FAP), which is the probability that the Stokes V or null profile can be reproduced by purely random noise.
A detailed description of our analysis is in preparation (Stanley et al., in prep).

\section{Results}
We find no evidence via longitudinal magnetic field measurement or FAP for a magnetic field at the surface of any of the stars in our sample. 
This is in agreement with the preliminary analysis of the MiMeS sample \citep{2016ASPC..506..207W}. 

Since B$_\ell$ is the line of sight magnetic field, its strength can vary as the star rotates based on the configuration of the magnetic field with respect to the stellar rotation axis.
A more useful value for comparing the magnetism of Classical Be stars to that of other massive stars would be the polar field strength assuming a dipole field topology (Bpole).
This assumption of a dipolar topology is fair given that massive stars are well approximated by this topology \citep{2017MNRAS.465.2432G,Bagnulo2006}.
To calculate Bpole, we use the Python package pyRaven (https://github.com/veropetit/pyRaven) to apply the Bayesian statistical method described by \cite{2012MNRAS.420..773P}.
This method directly models the Stokes V signal with a dipolar field model to find the probability that an observation can be described by a star with a magnetic field of some strength and topology.
Using this method, we \textit{still} detect no strong evidence of a magnetic field for any star in the sample. 
Our magnetic upper limits calculated from the 68\% credible region (roughly equivalent to 1 sigma error bars) are between about 10 G and 850 G with a median around 100 G. This is in agreement with the preliminary results of \citep{2016ASPC..506..207W} which report a similar range of 68\% upper limits but have a slightly lower median of around 90 G due to different stars being used in their analysis.

\begin{figure}
\centering
\includegraphics[width=12cm]{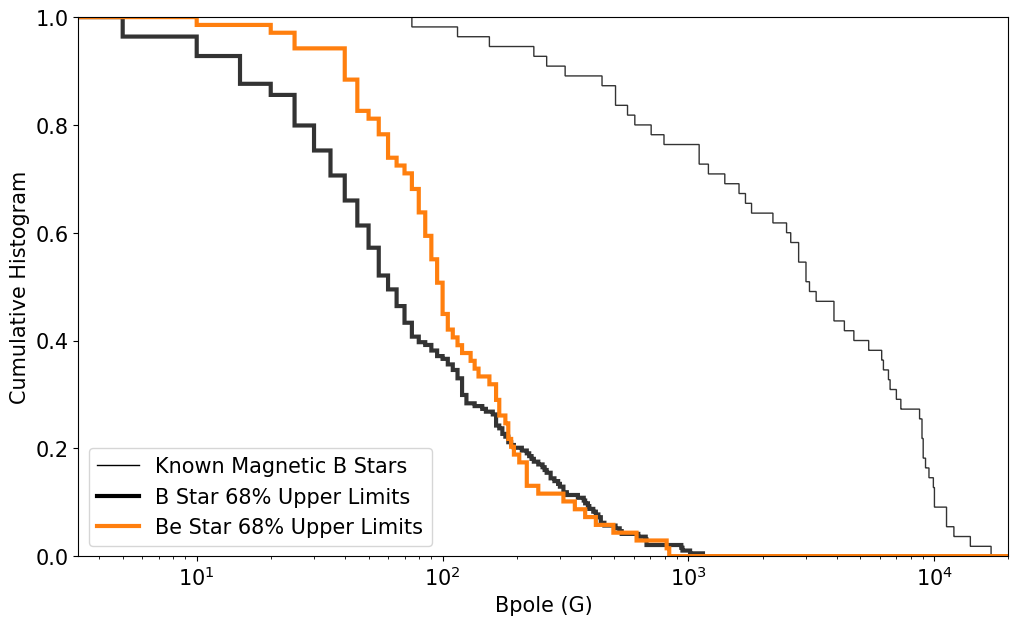}
\begin{minipage}{12cm}
\centering
\caption{\textit{Thick lines} - Cumulative histogram of magnetic Bpole upper limits (G) derived from the 68\% credible regions for the Classical Be stars (orange) and for the non-magnetic normal B-type stars (black) (Natan et al., in prep). \textit{Thin blue line} - Distribution of known field strengths for known magnetic B-type stars \citep{2019MNRAS.490..274S}.}
\label{fig:fig1}
\end{minipage}

\end{figure}

This method is also useful in that it provides a good way to characterize the detection upper limit of the dipolar magnetic field for our non-detections.
Figure \ref{fig:fig1} shows the cumulative histogram of magnetic upper limits calculated from the 68\% credible region. 
The Classical Be star upper limits are shown as the thick orange line, the upper limits for the MiMeS normal B-type stars calculated from a similar magnetic analysis of the non-magnetic normal B stars (Natan et al., in prep) are shown as the thick blue line, and the dipolar field strength distribution of known magnetic B-type stars is shown as the thin blue line \citep{2019MNRAS.490..274S}.
We see that the upper limits for non-magnetic B and Be stars are similar, indicating that detecting magnetic fields on normal B-type stars is just as difficult as it is for Be stars for the observations obtained by the MiMeS survey.
Since magnetic B-type stars do exist (and their distribution is well separated from the upper limits), this implies that the lack of observed, strongly magnetic Be stars is likely physical rather than observational.
Furthermore, we find that the mean 68\% upper limit for Classical Be stars is \textasciitilde 100 G.
This value is consistent with the results of \cite{2018MNRAS.478.3049U} who find that a magnetic field stronger than \textasciitilde 100 G is able to completely destroy a Keplerian disk, thus preventing the star from being classified as a Classical Be star.
This supports the view that the lack of strongly magnetic Be stars is due to a fundamental incompatibility between a stellar magnetic field and the existence of a Keplerian disk.

One other possibility is that magnetic Be stars do exist in the MiMeS Survey, however we simply missed them due to our sample selection or their magnetic/rotational orientation.
To test how likely this scenario could be, we inject synthetic magnetic fields at random orientations following the known distribution of field strengths of magnetic B-type stars from Figure \ref{fig:fig1} into \textasciitilde 10\% of the Be stars.
We then perform the same analysis described above to find the detection upper limits and the recovered magnetic incidence.
This process was repeated 250 times.
Of the 250 trials, when Be stars follow the same magnetic incidence and properties of normal B-type stars, we find that in only 32 trials (\textasciitilde 13\%), no magnetic Be stars are detected at all.
Thus, it is very unlikely that Be stars in the MiMeS Survey follow the same magnetic rules as other massive stars, but have simply remained undetected.

Previous studies claim magnetic detections for classical Be stars \citep{Hubrig2007,Hubrig2009}. However, a re-analysis of the data concluded that these detections were spurious \citep{Bagnulo2012}. Furthermore, new claims of magnetic Be stars \citep{Hubrig2026} have been published based on the identification of features in high-resolution Stokes V profiles. However, an examination of these profiles reveals puzzling correlations in the noise that may give rise to spurious signatures. We suspect that this may be the case given that many of the reported features appear localized, and do not span the entire line profile, or are significantly off-centered relative to the center of Stokes I. As such, we do not consider these claims of magnetic Be stars to be reliable.

\section{Summary}
With our hybrid analysis of the Classical Be star sample in the MiMeS Survey, we do not detect any magnetic fields.
Based on a comparison with the MiMeS B-type star sample, we confirm that the Classical Be stars in the MiMeS Survey do not host strong, dipolar magnetic fields.
The reason for this lack of strongly magnetic Be stars is likely closely related to the incompatibility between strong magnetic fields and the presence of a Keplerian disk. 
A strongly magnetic B-type star will be unable to generate a disk and thus will never be classified as a "Classical Be star". 
However, the presence of weak, large-scale, stable magnetic fields as is the case, e.g., for the rapidly rotating A star Vega \citep{2009A&A...500L..41L} and Am stars \citep{Blazere2016}, or weak complex magnetic fields akin to the magnetic fields of low mass stars, remain intriguing possibilities for future work investigating magnetism in Be stars.



\begin{acknowledgments}
The authors thank all other members of the MiMeS collaboration for their support. This material is based upon work supported by the National Science Foundation under Grant AST-2108455, AST-2107871, and NASA Grant 80NSSC20M0045. This research has made use of the SIMBAD database operated at CDS, Strasbourg (France), the BeSS database, operated at LIRA, Observatoire de Meudon (France), the VALD database, operated at Uppsala University, the Institute of Astronomy RAS in Moscow, and the University of Vienna, and of NASA's Astrophysics Data System (ADS). We also wish to thank the Programme National de Physique Stellaire (PNPS) for their support to MiMeS. 
PS acknowledges funding from the Fulbright U.S. Student Program, which is sponsored by the U.S. Department of State and the Franco-American Fulbright Commission. Views and opinions expressed are however those of the author(s) only and do not necessarily reflect the official views of the Fulbright Program, the Government of the United States, or the Franco-American Fulbright Commission.
CPF acknowledges funding from the Estonian Research Council grant TARISTU24-TK3 under ESA Estonia research infrastructure.
GW acknowledges support in the form of a Discovery Grant from the Natural Science and Engineering Research Council of Canada.
Funded/Co-funded by the European Union (ERC, MAGNIFY, Project 101126182 ). Views and opinions expressed are however those of the author(s) only and do not necessarily reflect those of the European Union or the European Research Council. Neither the European Union nor the granting authority can be held responsible for them.
\end{acknowledgments}

\begin{furtherinformation}

\begin{orcids}

\orcid{0000-0002-0378-0140}{Patrick}{Stanley}
\orcid{0000-0002-7703-6701}{Tali}{Natan}
\orcid{0000-0002-5633-7548}{V\'eronique}{Petit}
\orcid{0000-0002-9023-7890}{Colin P.}{Folsom}
\orcid{0000-0002-2919-6786}{Jonathan}{Labadie-Bartz}
\orcid{0000-0003-2580-1464}{Mary}{Oksala}

\end{orcids}

\begin{authorcontributions}

\noindent Stanley P.: Analysis, software, project administration, writing - original draft

\noindent Natan N.: Analysis, software, writing - review \& editing

\noindent Petit V.: project administration, software, writing - review \& editing

\noindent Neiner C.: Sample selection, validation, writing - review \& editing

\noindent Wade G.: Sample selection, validation, writing - review \& editing

\noindent Folsom C. P.: Software, methods, writing - review \& editing

\noindent Labadie-Bartz J.: Sample selection, validation, writing - review \& editing

\noindent MacDonald J.: Methods, writing - review \& editing

\noindent Oksala M.: Sample selection, validation, writing - review \& editing

\end{authorcontributions}

\begin{conflictsofinterest}
The authors declare that there are no conflicts of interest. 
\end{conflictsofinterest}

\end{furtherinformation}



%

\bibliographystyle{bullsrsl-en}

\bibliography{PStanley.bib}

\end{document}